%% file: main.tex
\documentclass[conference,9pt]{IEEEtran}

\usepackage{algpseudocode}
\algtext*{EndWhile}
\algtext*{EndIf}
\algtext*{EndFor}
\algtext*{EndProcedure}
\usepackage{amsmath}
\usepackage{amssymb}
\usepackage{array}
\usepackage{algorithm}
\usepackage{bm}
\usepackage[bookmarks=false, hidelinks]{hyperref}
\usepackage[noadjust]{cite}
\usepackage{comment}
\usepackage[inline]{enumitem}
\usepackage{epsfig}
\usepackage{etoolbox}
\usepackage{fancybox}
\usepackage{float}
\usepackage{listings}
\usepackage{mathrsfs}
\usepackage{multirow}
\usepackage{multicol}
\usepackage{pifont}
\usepackage{placeins}
\usepackage{rotating}
\usepackage{setspace}
\usepackage{soul}
\usepackage{graphicx}
\usepackage{subcaption}
\usepackage{threeparttable}
\usepackage{times}
\usepackage{url}
\usepackage{upgreek}
\usepackage{verbatim}
\usepackage{wrapfig}
\usepackage[dvipsnames]{xcolor}
\usepackage{authblk}
\usepackage[]{siunitx}
\usepackage[super]{nth}
\usepackage{tabularx}
\usepackage{supertabular}
\usepackage{tikz}
\usepackage{bbm}
\usepackage{blindtext}
\usepackage{booktabs}
\usepackage{diagbox}
\usepackage{bbding}
\usepackage{tablefootnote}
\usepackage[font=small]{caption}

\usepackage{tikz}

\definecolor{codegreen}{rgb}{0,0.6,0}
\definecolor{codegray}{rgb}{0.5,0.5,0.5}
\definecolor{codepurple}{rgb}{0.58,0,0.82}
\definecolor{backcolour}{rgb}{0.95,0.95,0.92}

\lstdefinestyle{mystyle}{
  backgroundcolor=\color{backcolour},   commentstyle=\color{codegreen},
  keywordstyle=\color{magenta},
  numberstyle=\tiny\color{codegray},
  stringstyle=\color{codepurple},
  basicstyle=\ttfamily\footnotesize,
  breakatwhitespace=false,         
  breaklines=true,                 
  captionpos=b,                    
  keepspaces=true,                 
  numbers=left,                    
  numbersep=5pt,                  
  showspaces=false,                
  showstringspaces=false,
  showtabs=false,                  
  tabsize=2
}
\usepackage{colortbl}
\usepackage{dcolumn}

\definecolor{greenDeep}{RGB}{0,170,0}
\definecolor{greenSlightDeep}{RGB}{0,205,0}
\definecolor{greenShallow}{RGB}{0,255,0}
\definecolor{greenShallower}{RGB}{160,255,0}
\definecolor{orangeShallow}{RGB}{255,190,0}
\definecolor{orangeDeep}{RGB}{255,80,0}
\definecolor{orangeDeeper}{RGB}{255,40,0}
\definecolor{redDeep}{RGB}{255,0,0}

\definecolor{redLight}{RGB}{255,128,114}

\def\zz#1{%
\ifdim#1pt>4.9pt\cellcolor{greenDeep}\else
\ifdim#1pt>3.9pt\cellcolor{greenSlightDeep}\else
\ifdim#1pt>2.9pt\cellcolor{greenShallower}\else
\ifdim#1pt>2.9pt\cellcolor{yellow}\else
\ifdim#1pt>1.9pt\cellcolor{orangeShallow}\else
\ifdim#1pt>1.9pt\cellcolor{orange}\else
\ifdim#1pt>0.9pt\cellcolor{orange}\else
\ifdim#1pt>0.9pt\cellcolor{orangeDeep}\else
\cellcolor{orangeDeep}\fi\fi\fi\fi\fi\fi\fi\fi
#1}

\graphicspath{{./_fig/}}

\makeatletter
\renewcommand\footnoterule{%
  \kern-3\p@
  \hrule\@width0.4\columnwidth
  \kern2.6\p@}
  \makeatother

\definecolor{ours}{RGB}{226,239,218}

\usepackage[hang,flushmargin]{footmisc}

\definecolor{lightgreen}{RGB}{198, 224, 183}
\definecolor{lightred}{RGB}{240, 205, 176}

\begin{document}

\title{\fontsize{19pt}{\baselineskip}\selectfont
SPoTT: \underline{S}patio-Temporal \underline{Po}int Cloud Modeling for \underline{T}ransient \underline{T}hermal Analysis in 3D/3.5D ICs with Physics-Guided Learning}

\author[]{\fontsize{12}{12}\selectfont
Yao Lu\textsuperscript{1},
Qijun Zhang\textsuperscript{1},
Ziyan Guo\textsuperscript{1},
Mengming Li\textsuperscript{1},
Yugao Zhu\textsuperscript{1},
Bing Li\textsuperscript{2},
Darong Huang\textsuperscript{3},
Zhiyao Xie\textsuperscript{1*}
\vspace{-6pt}}

\affil[]{\fontsize{10}{10}\selectfont
\textsuperscript{1}Hong Kong University of Science and Technology\\
\textsuperscript{2}Institute of Microelectronics, Chinese Academy of Sciences\\
\textsuperscript{3}The University of Hong Kong
\vspace{-7pt}}


\maketitle

\begingroup\renewcommand\thefootnote{$*$}
\footnotetext{Corresponding Author}
\endgroup

\input{_txt/abstract}

\input{_txt/1_introduction}
\input{_txt/2_preliminaries}
\input{_txt/3_Methodology}
\input{_txt/4_experiment}

\input{_txt/5_conclusion}

\bibliographystyle{IEEEtran}
\bibliography{references_1, references_2}
\end{document}

%% file: _txt/abstract.tex
\begin{abstract}
Accurate transient thermal analysis is critical for reliability and design optimization in modern 3D/3.5D ICs. However, existing methods either rely on computationally expensive numerical solvers or learning-based models that assume structured grids or static mappings, limiting applicability to irregular 3D geometries and dynamic behavior. 
In this work, we introduce SPoTT, a physics-guided spatio-temporal point cloud framework for transient thermal analysis in 3D/3.5D ICs. We formulate temperature prediction as a dynamical process on irregular point clouds, where thermal evolution is modeled via autoregressive updates driven by power inputs. A graph-based representation captures spatial interactions, and local temperature differences between neighboring points are incorporated to model heat diffusion in a physically consistent manner. SPoTT enables efficient multi-step thermal prediction through stable autoregressive rollout. Experiments on our dataset show that SPoTT achieves a chip-domain MAE of only 1.16\,K while providing about 400$\times$ speedup over commercial FEM solvers. Also, SPoTT generalizes well across different 3D/3.5D IC designs, making it a promising surrogate for design-stage thermal analysis.
\end{abstract}

%% file: _txt/1_introduction.tex
\section{Introduction}
\label{sec:introduction}

Thermal management has become a critical bottleneck in modern integrated circuit (IC) design, especially with the rapid adoption of 3D integration technologies~\cite{wang2024exploiting,wang2025hisim,ku2025innovative}. 
Reliable thermal analysis is essential for reliability assurance, hotspot mitigation, and informed co-optimization across architecture and physical design.
Compared to 2D ICs, 3D/3.5D ICs introduce significantly higher power density and complex vertical heat dissipation paths, making thermal behavior harder to model and predict.

Conventional finite-element method (FEM) or finite-difference method (FDM) solvers such as COMSOL, Cadence Celsius, and ANSYS Icepak are widely adopted for high-fidelity thermal analysis. However, they are computationally expensive and difficult to integrate into fast design iterations, often requiring hours to simulate a single power trace. Recent learning-based approaches~\cite{liu2023deepoheat,yu2025deepoheat,huang2025self,zhou2025asrr,ma2021tap,chen2022fast,kumar2022ml,zhu2024fasttherm,yang2025efficient,wang2024aro} provide a substantially more efficient alternative, and demonstrate the promise of data-driven thermal prediction for early-stage analysis.

As summarized in Table~\ref{tab:thermal_comparison}, existing methods can be compared in terms of temporal scope, spatial representation, dynamics modeling, and generalization. 
In particular, prior studies remain \textbf{limited in three aspects} that are all critical for design-stage deployment: transient temperature modeling, irregular 3D/3.5D representation, and cross-configuration generalization.

\textbf{Limitation 1: Limited transient temperature modeling.}
Many prior works only focus on steady-state thermal estimation~\cite{liu2023deepoheat,yu2025deepoheat,huang2025self,zhou2025asrr,ma2021tap,chen2022fast} and fail to capture temporal behavior. 
We point out that \emph{transient} thermal analysis is essential because workloads and design decisions depend on temperature evolution over time rather than on a single thermal snapshot~\cite{juan2012learning,kumar2022ml}. 
Although recent studies~\cite{wang2024aro,yang2025efficient} explore transient modeling, they still remain limited in representation and generalization, as we will introduce below. 

\textbf{Limitation 2: Inadequate representation of irregular 3D geometry.}
We argue that an effective representation (i.e., how the circuit structure is encoded for learning) for design-stage 3D/3.5D thermal prediction should (i) capture \emph{irregular stacked geometry} and packaging interfaces and (ii) support \emph{local, anisotropic} heat-transfer interactions along both lateral and vertical directions~\cite{Bronstein_2017,qi2017pointnetdeephierarchicalfeature}. This is crucial because thermal coupling is highly structure-dependent and the same power distribution can induce different hotspot patterns under different die placements, interconnect structures, and material stacks. However, many existing learning-based approaches~\cite{liu2023deepoheat,yu2025deepoheat,zhu2024fasttherm,ma2021tap,yang2025efficient,wang2024aro} rely on 2D projections, structured grids, or other low-dimensional abstractions. Such representations tend to blur vertical coupling and interface effects, and they often impose rigid discretization that poorly fits irregular 3D/3.5D layouts.

\textbf{Limitation 3: Insufficient design-stage generalization and applicability.}
A practical design-stage thermal analysis method should transfer across unseen stacking configurations. Although the recent study~\cite{yang2025efficient} provides an early effort in learning-based transient thermal prediction for 3D ICs, its setup still assumes relatively fixed structural conditions and reports limited cross-configuration transferability.
Some prior studies~\cite{zhu2024fasttherm,ma2021tap} focus on 2D or 2.5D IC and cannot be directly transferred to 3D/3.5D configurations. Some other works~\cite{kumar2022ml} focus on on-chip optimization for a specific design rather than design-stage prediction. 
Consequently, generalization to unseen stacking configurations and to early-stage design workflows remains unexplored.

\begin{figure}[!t]
\centering
\includegraphics[width=0.48\textwidth]{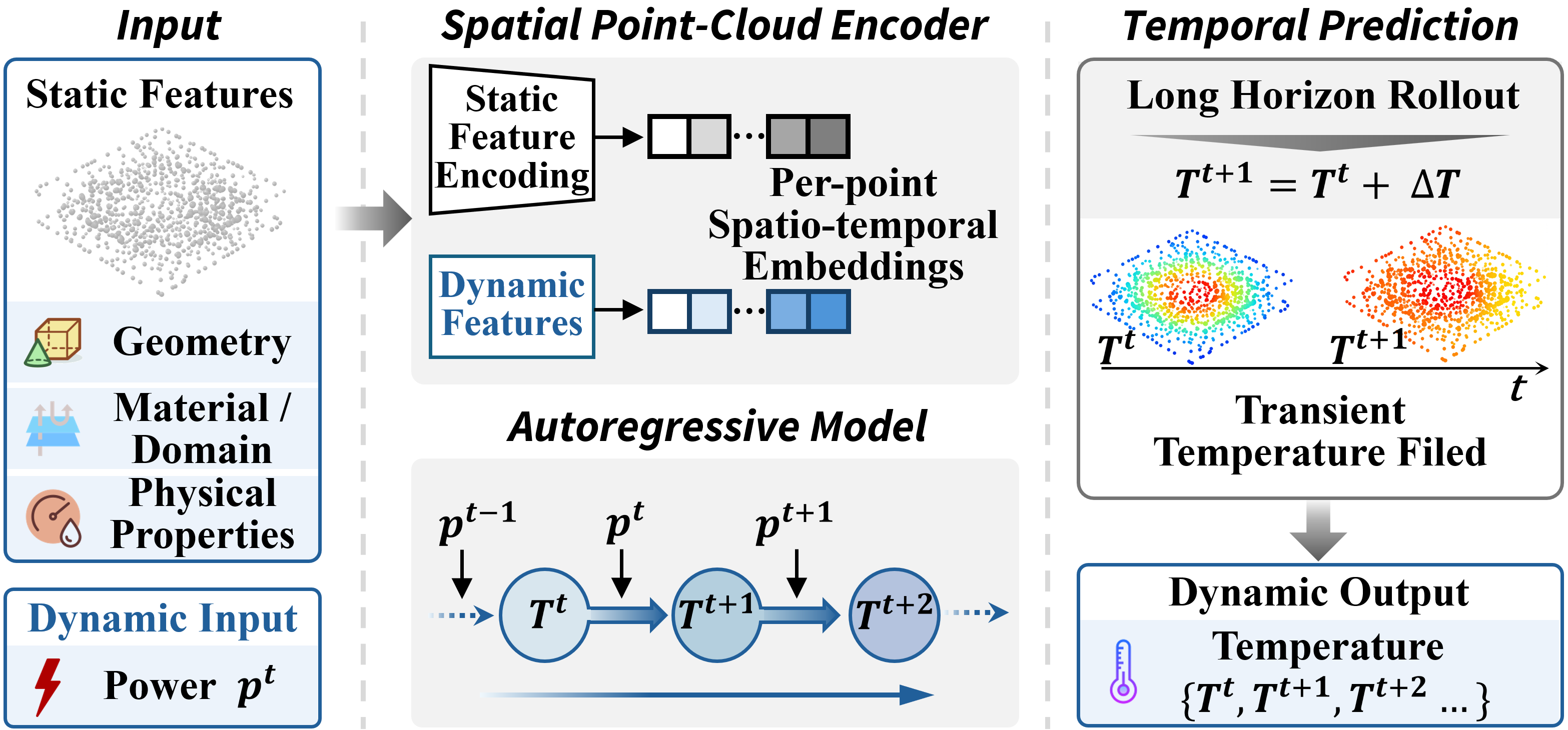}
\caption{
Overview of SPoTT. Given static structural attributes and dynamic thermal inputs, SPoTT encodes spatial context and thermal states on irregular 3D/3.5D IC point clouds. 
An autoregressive model captures temporal evolution under dynamic power inputs and performs long-horizon rollout for transient temperature prediction.
}
\label{fig:intro}
\vspace{-.2in}
\end{figure}

These limitations call for a fundamentally different modeling paradigm that can naturally represent irregular 3D structures while preserving local heat-transfer behavior and temporal evolution.

Accordingly, we propose \textbf{SPoTT} and decompose design-stage 3D/3.5D IC transient thermal analysis into three tightly coupled steps for structure representation, spatial interaction modeling, and temporal evolution modeling: 

(1) \emph{Structure representation on complex stacked geometry}. The model must encode irregular multi-die geometry together with heterogeneous physical properties (e.g., conductivity, density, and heat capacity), so that stacked interfaces and vertical heat paths are faithfully represented. As shown in Fig.~\ref{fig:intro}, SPoTT realizes this through a point-cloud-based encoding of \textbf{static structural and material context}, preserving geometric irregularity without relying on grid discretization. 

(2) \emph{Spatial interaction modeling for heat transfer}. Neighborhood-level thermal exchange and anisotropic coupling across layers and materials must be captured instead of relying on overly simplified planar assumptions. SPoTT addresses this by constructing a \textbf{spatial interaction graph} over irregular points, enabling local thermal interactions to be learned from geometric and material features. 

(3) \emph{Temporal evolution modeling under dynamic power}. Dynamic power excitation must be mapped to stable temperature state updates over time, where the model captures the dependency of future temperature on both current inputs and prior thermal states. Moreover, this formulation must support accurate multi-step rollout (i.e., the process of predicting a temperature sequence over a horizon), while maintaining robustness across unseen power patterns and diverse 3D/3.5D configurations. 
SPoTT achieves this through \textbf{autoregressive thermal state updates} under dynamic power inputs.

\begin{table}[!t]
\centering
\resizebox{\linewidth}{!}{
    \renewcommand{\arraystretch}{0.92} %
\begin{tabular}{c||c|c|c|c|c}
\toprule
\textbf{Work} & \textbf{\begin{tabular}[c]{@{}c@{}}Temporal\\ Scope\end{tabular}} & \textbf{\begin{tabular}[c]{@{}c@{}}Dynamics\\ Modeling\end{tabular}} & \textbf{3D Support} & \textbf{\begin{tabular}[c]{@{}c@{}}Geometry\\ Representation\end{tabular}} & \textbf{Generalization}$^\dagger$ \\
 
\midrule\midrule
DeepOheat~\cite{liu2023deepoheat,yu2025deepoheat} & \multirow{5}{*}{Steady} & \multirow{5}{*}{-} & 3D & Grid-based & \Checkmark \\
SAU-FNO~\cite{huang2025self} &  &  & 3D & Grid-based & \XSolidBrush  \\
ASRR-PINN~\cite{zhou2025asrr} &  &  & 3D & Collocation-based & \Checkmark \\
TAP-2.5D~\cite{ma2021tap} &  &  & 2.5D & Floorplan-based & \XSolidBrush \\
Chen~\cite{chen2022fast} &  &  & 3D & Graph-based & \Checkmark \\
\midrule
Kumar$^\ast$~\cite{kumar2022ml} & \multirow{4}{*}{Transient} & Explicit & 2.5D/3D & Grid-based & \XSolidBrush \\
FaStTherm~\cite{zhu2024fasttherm} &  & Explicit & 2D & Grid-based & \XSolidBrush \\
ARO~\cite{wang2024aro} &  & Implicit & 3D & Grid-based & \XSolidBrush \\
Yang~\cite{yang2025efficient} &  & Implicit & 3D & Feature-based & \XSolidBrush \\
\midrule
\rowcolor[HTML]{C6EFCE}
\textbf{SPoTT (ours)} & \textbf{Transient} & \textbf{Explicit} & \textbf{3D/3.5D} & \textbf{Point-cloud} & \textbf{\Checkmark} \\
\bottomrule
\end{tabular}
}
    \begin{tablenotes} 
       \item $^\ast$ Kumar~\cite{kumar2022ml} targets the \textbf{on-chip} stage, whereas SPoTT (this work) targets the \textbf{design stage}. Therefore, we do not perform a detailed comparison with Kumar~\cite{kumar2022ml} in this table.
       \item $^\dagger$ ``Generalization'' indicates whether a trained model is evaluated on unseen \textbf{ 3D/3.5D IC designs/configurations} without design-specific retraining or fine-tuning. Separate training and testing for each design does not meet this criterion.
    \end{tablenotes}
\caption{Comparison of representative learning-based thermal prediction approaches for ICs.}
\vspace{-0.2in}
\label{tab:thermal_comparison}
\end{table}

The design of SPoTT directly addresses the aforementioned limitations: 
\ding{182} \textbf{Transient dynamics}. SPoTT models temperature as iterative state evolution rather than one-shot regression, enabling stable long-horizon prediction. 
\ding{183} \textbf{3D/3.5D representation mismatch}. SPoTT adopts point-cloud graph modeling instead of rigid grid or projection assumptions, preserving geometric irregularity and multi-directional thermal coupling. 
\ding{184} \textbf{Cross-configuration generalization}. SPoTT employs physically structured updates and efficient autoregressive inference, improving transferability across unseen configurations in the design stage. 

\textbf{Our key contributions are summarized as follows:}
\begin{itemize}
    \item We propose \textbf{SPoTT}, a physics-guided spatio-temporal point cloud framework for design-stage transient thermal analysis in 3D/3.5D ICs, enabling learning on irregular geometries without structured meshes or volumetric grids.

    \item We introduce a \textbf{physics-guided spatial interaction modeling} that models heat diffusion via local temperature differences between neighboring points, improving physical consistency on irregular 3D/3.5D structures.

    \item We develop \textbf{autoregressive thermal state updates} for stable multi-step thermal forecasting under dynamic power inputs, improving long-horizon rollout behavior and cross-configuration generalization.

    \item We demonstrate that SPoTT achieves \textbf{high accuracy, strong cross-configuration generalization, and high efficiency} on a diverse 3D/3.5D IC thermal benchmark, offering a scalable alternative to conventional solver-based analysis. A design-stage thermal-aware die layout case study further shows its practical value for fast exploration before FEM validation.
\end{itemize}

%% file: _txt/2_preliminaries.tex
\section{Background and Motivation}
\label{sec:background}

Thermal behavior in integrated circuits is governed by power dissipation and spatial heat transfer. In 3D and 3.5D ICs, stacking, advanced interconnects, and heterogeneous packaging introduce richer conduction paths and stronger structural dependence than in conventional 2D designs.

In \textbf{3D ICs}, vertically stacked device layers are connected through TSVs, micro-bumps, and related interfaces. These features create heterogeneous conduction paths, so effective thermal conductivity and interface resistance vary strongly by region and by vertical-versus-lateral direction~\cite{woon2023thermal,bailey2024package}. As a result, local temperature depends not only on local power dissipation but also on the thermal state of neighboring regions across irregular 3D geometry over the full stack. \textbf{3.5D ICs} further increase thermal complexity because they combine vertical integration with lateral integration styles similar to 2.5D packaging, where multiple chiplets are arranged side by side on an interposer or package substrate. Consequently, thermal behavior can vary substantially across configurations even when the constituent chiplets and workloads are similar.

\begin{figure}[!t]
    \centering
    \begin{subfigure}{0.488\linewidth}
      \centering
      \includegraphics[width=\linewidth]{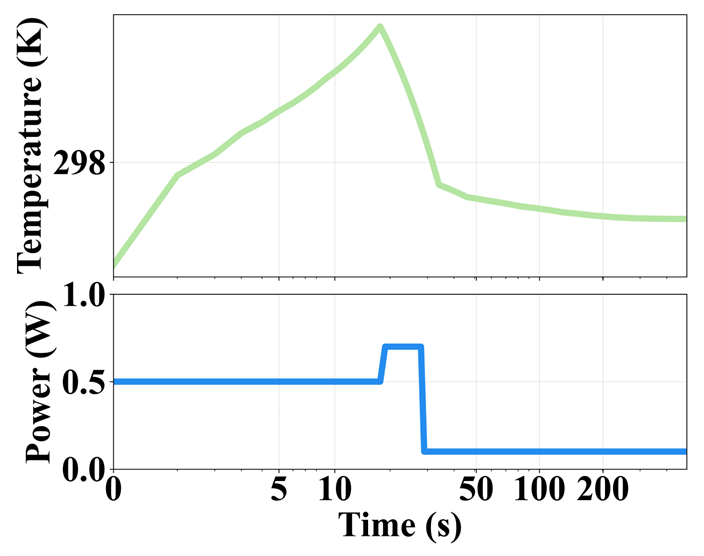}
      \vspace{-0.2in}
      \caption{Power \& Temp. of Die 1.}
      \label{fig:sub_a}
    \end{subfigure}
    \hfill
    \begin{subfigure}{0.488\linewidth}
      \centering
      \includegraphics[width=\linewidth]{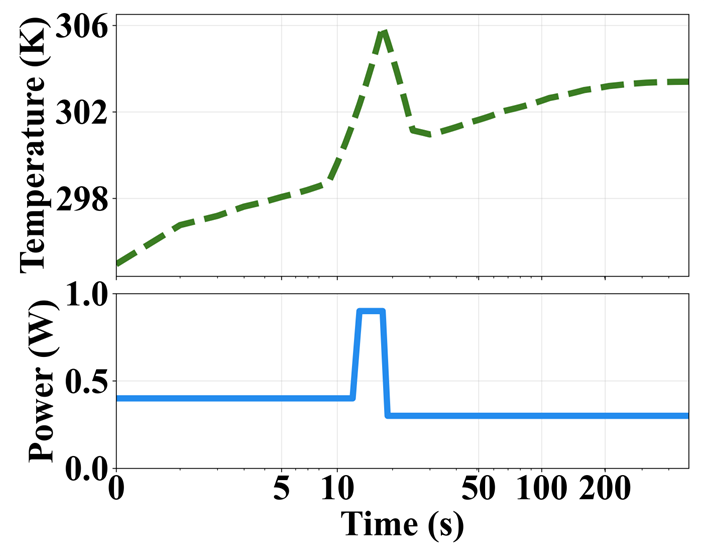}
      \vspace{-0.2in}
      \caption{Power \& Temp. of Die 2.}
      \label{fig:sub_b}
    \end{subfigure}
    
    
    \begin{subfigure}{0.488\linewidth}
      \centering
      \includegraphics[width=\linewidth]{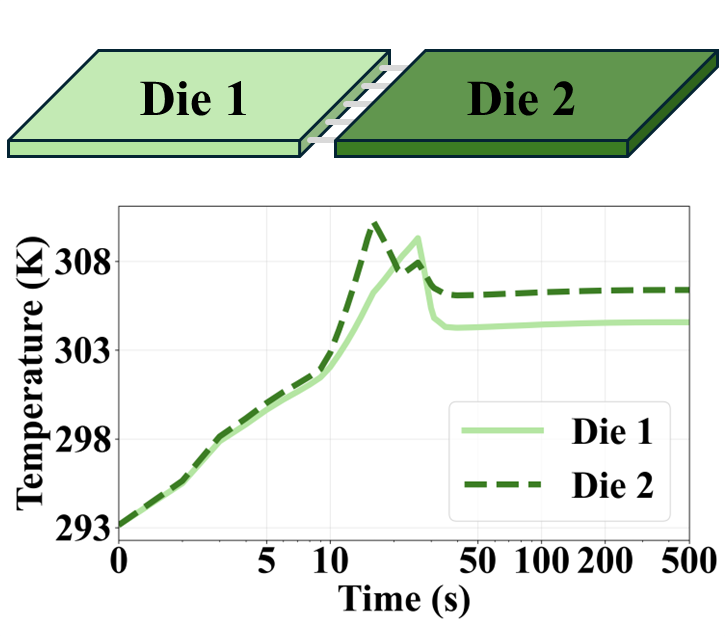}
      \vspace{-0.2in}
      \caption{Side-by-side (2.5D) placement.}
      \label{fig:sub_c}
    \end{subfigure}
    \hfill
    \begin{subfigure}{0.488\linewidth}
      \centering
      \includegraphics[width=\linewidth]{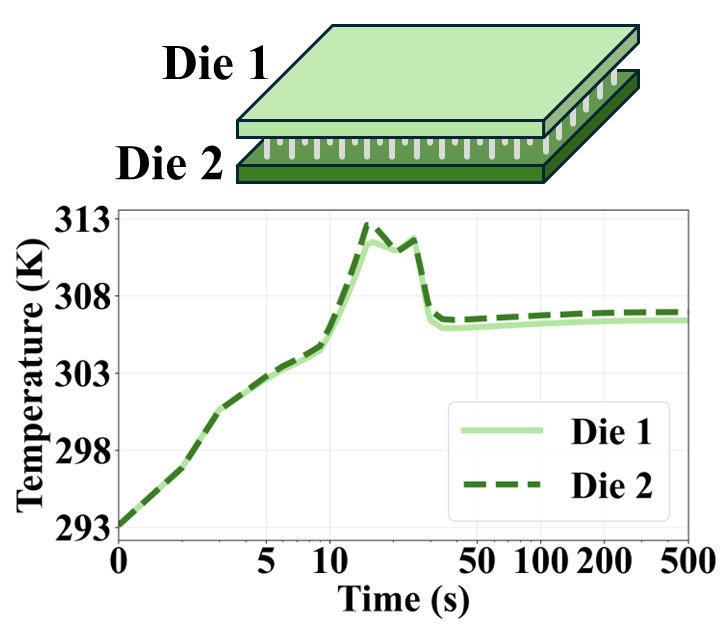}
      \vspace{-0.2in}
      \caption{Vertically stacked placement.}
      \label{fig:sub_d}
    \end{subfigure}
    \caption{
        Thermal behavior under different chiplet configurations. (a)-(b) power and temperature of Die~1 and Die~2; (c)-(d) are the average chip temperature evolution over 0-500 s. The comparison highlights the impact of spatial configuration on thermal coupling and the limitation of 2D-based modeling in capturing vertical interactions.
    }
    \label{fig:related}
    \vspace{-0.2in}
    \end{figure}

Fig.~\ref{fig:related} provides an intuitive example.\footnote{The time axis in Fig.~\ref{fig:related} is plotted in $\log(t)$ to better visualize temperature convergence behavior. This is a common view-optimization strategy provided in commercial FEM tools such as COMSOL.} Two identical chiplets under the same power can show different thermal interaction depending on arrangement. In a 2.5D-style side-by-side layout, coupling is mainly lateral. In a vertically stacked layout, cross-layer coupling is stronger and heat accumulation behavior changes. Temporally, the temperature field responds with delay due to thermal inertia in dies, interconnects, and package materials. Therefore, transient temperature evolution depends on both spatial interactions and prior thermal states. This variability makes transfer across layouts non-trivial. The challenge is particularly important for design-stage exploration, where configurations change frequently in practice.

\begin{figure*}[ht]
\centering
      \includegraphics[width=0.9\textwidth]{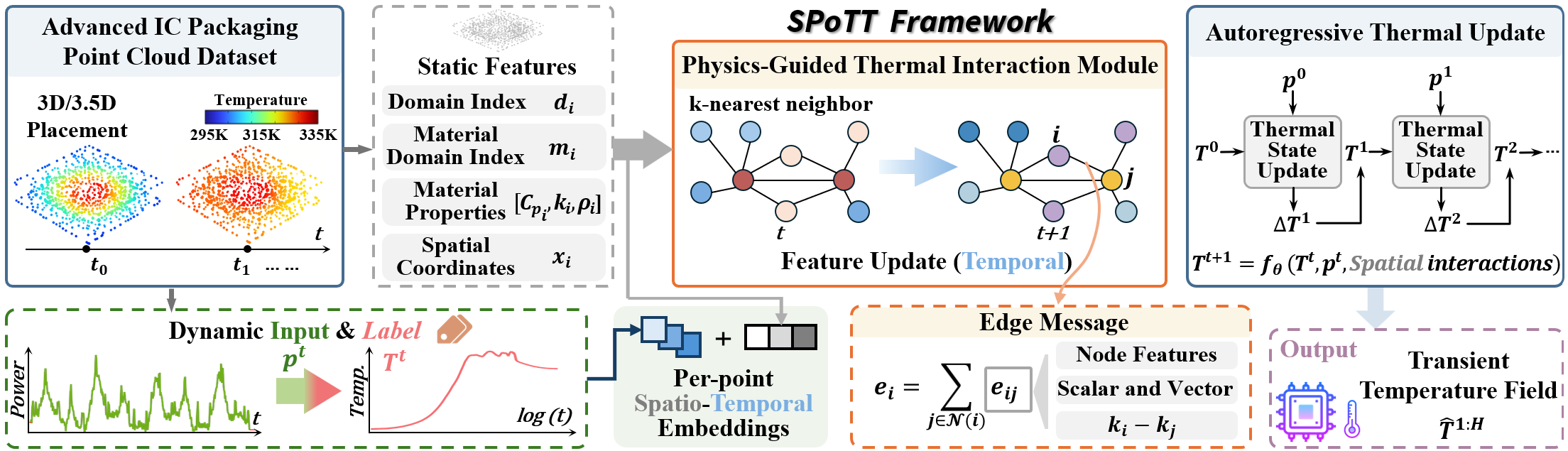}
      \vspace{-.05in}
      \caption{
      The framework of SPoTT. Given static structural attributes and dynamic inputs, SPoTT first encodes static features ($\mathbf{x}_i$, $c_{p_i}$, $k_i$, $\rho_i$, $d_i$, $m_i$) and dynamic features ($p_i^t$, $T_i^t$) on irregular 3D IC point clouds. A physics-guided thermal interaction module then models local heat transfer through neighborhood-based interactions. Finally, an autoregressive thermal update module predicts temperature evolution over time by iteratively updating thermal states under power workloads.
      }
      \label{fig:spott_framework}
      \vspace{-.2in}
      \end{figure*}

\section{Problem Formulation}
\label{sec:problem}
We formulate design-stage transient thermal analysis in 3D/3.5D ICs as a sequence prediction problem on an irregular spatial domain. A design is represented by a set of $N$ spatial points. Each point $i$ is associated with spatial coordinates $\mathbf{x}_i\in\mathbb{R}^3$, static features $\mathbf{s}_i$ (e.g., material properties), and dynamic variables at time $t$ including power $p_i^t$ and temperature $T_i^t$, where $T_i^t$ denotes the ground-truth \textbf{temperature label} at time step $t$. Let $\mathcal{N}(i)$ denote the spatial neighbors of point $i$. Given the input sequence of power and the initial temperature field, the goal is to predict the future temperature trajectory over a horizon (i.e., a future time period) of $H$ time steps 
\begin{equation}
\hat{\mathbf{T}}_i^{1:H}=\{\hat{T}_i^1,\hat{T}_i^2,\ldots,\hat{T}_i^H\}.
\end{equation}

In this work, we instantiate this general formulation with an autoregressive update
\begin{equation}
\hat{T}_i^{t+1}=f\!\left(\mathbf{x}_i,\mathbf{s}_i,p_i^t,\hat{T}_i^t,\mathcal{N}(i)\right),\quad t=0,\ldots,H-1,
\end{equation}
with initial condition $\hat{T}_i^0=T_i^0$. $\hat{T}_i^t$ denotes the predicted temperature at time step $t$.
The concrete parameterization of $f(\cdot)$ is presented in Section~\ref{sec:methodology}.

%% file: _txt/3_Methodology.tex
\section{SPoTT Framework}
\label{sec:methodology}

This section presents the SPoTT framework. As illustrated in Fig.~\ref{fig:spott_framework}, it follows a unified pipeline with three stages: input representation on irregular point clouds (Section~\ref{sec:representation}), physics-guided thermal update (Section~\ref{sec:physics-update}), and autoregressive rollout (Section~\ref{sec:temporal-modeling}).

\subsection{Input Representation}
\label{sec:representation}

SPoTT represents each 3D/3.5D IC design as an irregular point cloud with both static and dynamic attributes.

\subsubsection{Static Feature Encoding}
\label{sec:static-encoding}

Static feature encoding maps the raw static features of each point to an embedding used by the model. 
For point $i$, the raw static input includes the spatial coordinates $\mathbf{x}_i$, the material properties $c_{p_i}$, $k_i$, and $\rho_i$, the domain index $d_i$, and the material-domain index $m_i$. 
Here, $c_{p_i}$, $k_i$, and $\rho_i$ denote the specific heat capacity, thermal conductivity, and material density, respectively. The domain index $d_i$ indicates which structural domain the point belongs to, such as a die, bonding layer, or interposer region, while $m_i$ identifies its local material assignment. 
Before static encoding, $d_i$ and $m_i$ are encoded using learnable embedding layers, denoted by $\mathbf{r}^{dom}_i$ and $\mathbf{r}^{mat}_i$, respectively.
We denote the static embedding as $\mathbf{h}_i^{s}$, which serves as the feature representation of point $i$. It is obtained by encoding $\mathbf{x}_i$, $c_{p_i}$, $k_i$, $\rho_i$, $\mathbf{r}^{dom}_i$, and $\mathbf{r}^{mat}_i$ through a two-layer MLP static encoder $\phi_s(\cdot)$:
\begin{equation}
\mathbf{h}_i^{s}=\phi_s\!\left([\mathbf{x}_i,c_{p_i},k_i,\rho_i,\mathbf{r}^{dom}_i,\mathbf{r}^{mat}_i]\right)
\end{equation}

$\mathbf{h}_i^{s}$ helps SPoTT distinguish points that may be spatially close but belong to different structural regions or material stacks.

\subsubsection{Dynamic Feature}
\label{sec:dynamic-encoding}

Besides the static feature $\mathbf{h}_i^s$, each point is also associated with dynamic features at time step $t$, namely the current temperature $T_i^t$ and the current power input $p_i^t$. In SPoTT, these dynamic features are combined with $\mathbf{h}_i^s$ and directly used in the physics-guided thermal update at each step.

\subsubsection{Neighborhood Graph Construction}
\label{sec:graph-construction}

To model local thermal exchange on irregular point clouds, SPoTT treats the point cloud as a set of nodes, where each point corresponds to one node. For each node $i$, we define its neighbor set $\mathcal{N}(i)$ using $k$-nearest neighbors ($k$NN)~\cite{qi2017pointnetdeephierarchicalfeature} based on the static coordinates. These neighborhood relations then define a graph $\mathcal{G}=(\mathcal{V},\mathcal{E})$, where $\mathcal{V}$ and $\mathcal{E}$ denote the node and edge sets, respectively. The graph is fixed during prediction because the geometry is static for each configuration. For each edge $(i,j)\in\mathcal{E}$, we build a 7-dimensional edge feature $\mathbf{e}_{ij}$ for the edge between nodes $i$ and $j$:
\begin{equation}
\mathbf{e}_{ij}=
\left[
\mathbf{x}_j-\mathbf{x}_i,\;
\|\mathbf{x}_j-\mathbf{x}_i\|_2,\;
k_i,\;
k_j,\;
\langle \mathbf{h}_i^s,\mathbf{h}_j^s\rangle
\right]
\end{equation}

The edge feature $\mathbf{e}_{ij}$ is designed to describe the local thermal interaction between neighboring nodes. Specifically, $\mathbf{x}_j-\mathbf{x}_i$ and $\|\mathbf{x}_j-\mathbf{x}_i\|_2$ encode relative position and distance, which determine the direction and strength of local heat transfer, while $k_i$ and $k_j$ provide the thermal conductivity of the two nodes. $\langle \mathbf{h}_i^s,\mathbf{h}_j^s\rangle$ further measures the similarity of their static features.

\subsection{Physics-Guided One-Step Thermal Update}
\label{sec:physics-update}

Given the neighborhood graph, SPoTT predicts an explicit temperature increment $\Delta T_i^t$ at each time step. This increment is modeled through three physics-guided components, each parameterized by a dedicated learnable model: heat diffusion, power-driven source, and environmental leakage.

\subsubsection{Heat Diffusion Term}
\label{sec:diffusion-modeling}

The first component of the thermal update models local heat diffusion across neighboring points. The diffusion contribution at point $i$ and time step $t$ is written as
\begin{equation}
\sum_{j\in\mathcal{N}(i)} g_{ij}(T_j^t-T_i^t)
\end{equation}
where $(T_j^t-T_i^t)$ denotes the temperature difference between neighboring points. The interaction weight $g_{ij}$ is estimated from the edge feature $\mathbf{e}_{ij}$ through an edge MLP $\phi_g(\cdot)$ as follows:
\begin{equation}
g_{ij}=\mathrm{softplus}\!\left(\phi_g(\mathbf{e}_{ij})\right)
\end{equation}

The \texttt{softplus} function~\cite{dugas2000incorporating} is used to keep $g_{ij}$ non-negative, which preserves physically meaningful diffusion behavior. The learned weight adapts to geometry and material context, while the temperature difference preserves the physical direction of heat flow.

\subsubsection{Power-Driven Source Term}
\label{sec:source-term}

The second component models power-driven heat generation. Since the same power level can induce different thermal responses in different structural regions, the source is modeled by an MLP $\phi_{\mathrm{src}}(\cdot)$ conditioned on the static embedding $\mathbf{h}_i^s$ and the current power input $p_i^t$.
\begin{equation}
s_i^t=\phi_{\mathrm{src}}\!\left([\mathbf{h}_i^s,p_i^t]\right)
\end{equation}

where $s_i^t$ denotes the source contribution at point $i$ and time step $t$. 
This term allows SPoTT to capture heterogeneous heating behavior across materials and domains, rather than assuming a uniform mapping from power to temperature rise.

\subsubsection{Environmental Leakage Term}
\label{sec:leakage-term}

The third component accounts for heat dissipation to the environment. The leakage contribution is implemented as a non-negative response predicted from the static embedding $\mathbf{h}_i^s$ by an MLP-based leakage function $\phi_{\mathrm{leak}}(\cdot)$, multiplied by $(T_i^t-T_{\mathrm{amb}})$, where $T_{\mathrm{amb}}$ denotes the ambient temperature.
\begin{equation}
\ell_i^t=\mathrm{softplus}\!\left(\phi_{\mathrm{leak}}(\mathbf{h}_i^s)\right)\cdot(T_i^t-T_{\mathrm{amb}})
\end{equation}

where $\ell_i^t$ denotes the leakage contribution at point $i$ and time step $t$. The non-negative leakage response preserves physically meaningful dissipation behavior. It helps SPoTT account for boundary and package-related dissipation effects.

\subsubsection{Temperature Increment Integration}
\label{sec:deltaT-update}
Predicting a temperature increment rather than an absolute temperature makes each update more local and easier to control, which helps reduce error amplification during autoregressive rollout.
SPoTT combines the above components into an explicit temperature increment $\Delta T_i^t$, where $\Delta T_i^t$ denotes the predicted temperature change at point $i$ and time step $t$:
\begin{equation}
\Delta T_i^t=
\sum_{j\in\mathcal{N}(i)} g_{ij}(T_j^t-T_i^t)
+ s_i^t
- \ell_i^t.
\end{equation}
The temperature is then updated as
\begin{equation}
T_i^{t+1}=T_i^t+\Delta T_i^t.
\end{equation}

For the point set, the one-step update can be summarized as
\begin{equation}
\mathbf{T}^{t+1}=f_{\theta}\!\left(\mathbf{T}^{t},\mathbf{p}^{t},\mathcal{G},\mathbf{H}^{s}\right),
\end{equation}
where $\mathbf{T}^{t}=\{T_i^t\}_{i=1}^{N}$ denotes the temperature field, $\mathbf{p}^{t}=\{p_i^t\}_{i=1}^{N}$ denotes the power field, $\mathbf{H}^{s}=\{\mathbf{h}_i^s\}_{i=1}^{N}$ denotes the static embedding set, and $f_{\theta}(\cdot)$ denotes the learnable one-step update operator.

\subsection{Autoregressive Rollout for Long-Horizon Prediction}
\label{sec:temporal-modeling}

Based on the physics-guided one-step update, SPoTT performs multi-step transient prediction through autoregressive rollout. Starting from the initial temperature field $\hat{\mathbf{T}}^0=\mathbf{T}^0$, the model recursively predicts
\begin{equation}
\hat{\mathbf{T}}^{t+1}
=
f_{\theta}\!\left(\hat{\mathbf{T}}^{t},\mathbf{p}^{t},\mathcal{G},\mathbf{H}^{s}\right),
\qquad t=0,\ldots,H-1.
\end{equation}

During inference, the model always uses its own prediction $\hat{\mathbf{T}}^{t}$ as the input temperature for the next step. During training, however, directly rolling out only on model predictions can make optimization unstable in the early stage. We therefore adopt scheduled teacher forcing~\cite{bengio2015scheduled}: at each step, the next-state input is probabilistically chosen as either the ground-truth temperature $\mathbf{T}^{t}$ or the model prediction $\hat{\mathbf{T}}^{t}$, and the probability of using ground-truth input is gradually decayed over training. This design makes training progressively closer to inference while still providing stable supervision at the beginning of optimization.

\subsection{Learning Objectives}
\label{sec:training}

SPoTT is trained to optimize both transient prediction accuracy and rollout stability. To this end, we combine a primary temperature loss with auxiliary objectives over autoregressive rollout windows.

\subsubsection{Temperature Prediction Loss}
\label{sec:temp-loss}

The primary training objective supervises next-step temperature prediction over an autoregressive rollout window of length $H$:
\begin{equation}
\mathcal{L}_{temp}
=
\frac{1}{NH}
\sum_{t=0}^{H-1}
\sum_{i=1}^{N}
\left(\hat{T}_i^{t+1}-T_i^{t+1}\right)^2.
\end{equation}

\subsubsection{Temporal Consistency Supervision}
\label{sec:temporal-loss}

To better align training with the explicit increment-based update, we add an auxiliary temporal consistency loss:
\begin{equation}
\mathcal{L}_{temporal}
=
\frac{1}{NH}
\sum_{t=0}^{H-1}
\sum_{i=1}^{N}
\left(
(\hat{T}_i^{t+1}-\hat{T}_i^{t})-(T_i^{t+1}-T_i^{t})
\right)^2.
\end{equation}
This term supervises the predicted temperature increment and helps SPoTT focus on local temporal variation at each step rather than only on absolute temperatures.

\subsubsection{Spatial Smoothness Regularization}
\label{sec:spatial-loss}

We also use a lightweight spatial regularizer on the neighborhood graph:
\begin{equation}
\mathcal{L}_{spatial}
=
\frac{1}{|\mathcal{E}|H}
\sum_{t=0}^{H-1}
\sum_{(i,j)\in\mathcal{E}}
\left(\hat{T}_i^{t+1}-\hat{T}_j^{t+1}\right)^2.
\end{equation}
This regularizer encourages locally coherent predictions and reduces spurious oscillation on adjacent points.

\subsubsection{Overall Objective}
\label{sec:overall-loss}

The final training loss combines the main prediction loss with the two auxiliary terms:
\begin{equation}
\mathcal{L}
=
\mathcal{L}_{temp}
+\lambda_{temporal}\mathcal{L}_{temporal}
+\lambda_{spatial}\mathcal{L}_{spatial},
\end{equation}
where $\lambda_{temporal}$ and $\lambda_{spatial}$ balance temporal consistency supervision and spatial regularization, respectively.

%% file: _txt/4_experiment.tex
\section{Experiments}
\label{sec:experiments}

\begin{table}[!t]
\centering
\renewcommand{\arraystretch}{1.1}
\resizebox{0.46\textwidth}{!}{
\begin{tabular}{c||c|c|c}
\toprule
\textbf{Category} & \textbf{Variable} & \textbf{Description} & \textbf{Range [Unit]} \\
\midrule\midrule

\multirow{2}{*}{\textbf{Topo Config.}} 
& $N_{\text{stacks}}$ & Number of stacks & \{1,2,3\} \\
& $N_{\text{die}}$ & Number of stacked dies & \{2,3,4\} \\

\midrule

\multirow{4}{*}{\textbf{Geometry}} 
& $L_{x,y}^{(stack)}$ & 3D-stacked IC lateral size & 4--7 [mm] \\
& $L_z^{(stack)}$ & 3D-stacked IC thickness & 100--250 [$\mu$m] \\
& $L_{x,y}^{(mono)}$ & Monolithic die lateral size & 6--10 [mm] \\
& $L_z^{(mono)}$ & Monolithic die thickness & 300--800 [$\mu$m] \\

\midrule

\multirow{3}{*}{\textbf{Power Profile}} 
& $P$ & Power magnitude & 0--1.2 [W] \\
& $N_{\text{fluc}}$ & Number of fluctuations in 0--100\,s & 4--8 \\
& $T_{\text{prof}}$ & Power profile duration & 500 [s] \\

\bottomrule
\end{tabular}
}
\caption{Design variables and parameter ranges used for constructing the 3D/3.5D IC thermal dataset.}
\label{tab:dataset_variables}
\vspace{-.2in}
\end{table}

\begin{table*}[t]
    \centering
    \renewcommand{\arraystretch}{1.}
    \resizebox{0.95\textwidth}{!}{
    \begin{tabular}{c||cccccc||cccccc} \toprule
    \multirow{3}{*}{\textbf{\begin{tabular}[c]{@{}c@{}}Held-out\\ Topologies\end{tabular}}} & \multicolumn{6}{c||}{\textbf{Topology 1 (8 configurations, 34 cases)}} & \multicolumn{6}{c}{\textbf{Topology 2 (7 configurations, 26 cases)}} \\ \cline{2-13} 
     & \multicolumn{3}{c|}{\textbf{All (Avg.)}} & \multicolumn{3}{c||}{\textbf{Chip Domain (Avg.)}} & \multicolumn{3}{c|}{\textbf{All (Avg.)}} & \multicolumn{3}{c}{\textbf{Chip Domain (Avg.)}} \\ \cline{2-13} 
     & \textbf{MAE (K)} & \textbf{MAE\%} & \multicolumn{1}{c|}{\textbf{ME (K)}} & \textbf{MAE (K)} & \textbf{MAE\%} & \textbf{ME (K)} & \textbf{MAE (K)} & \textbf{MAE\%} & \multicolumn{1}{c|}{\textbf{ME (K)}} & \textbf{MAE (K)} & \textbf{MAE\%} & \textbf{ME (K)} \\ \midrule\midrule
    Yang~\cite{yang2025efficient} & 47.38 & 15.52 & \multicolumn{1}{c|}{45.82} & 18.85 & 5.96 & 10.89 & 38.64 & 12.88 & \multicolumn{1}{c|}{25.76} & 22.13 & 6.71 & 6.23 \\
    PC-XGBoost~\cite{chen2016xgboost} & 13.45 & 4.48 & \multicolumn{1}{c|}{9.23} & 9.82 & 3.05 & -6.15 & 14.39 & 4.48 & \multicolumn{1}{c|}{9.56} & 4.46 & 1.36 & -4.00 \\
    GraphSAGE~\cite{hamilton2017inductive} & 9.75 & 3.02 & \multicolumn{1}{c|}{-6.52} & 3.15 & 0.98 & -1.28 & 7.50 & 2.37 & \multicolumn{1}{c|}{-4.12} & 2.73 & 0.83 & -2.61 \\
    \textbf{SPoTT} & \cellcolor[HTML]{FADB8C}\textbf{5.07} & \cellcolor[HTML]{FADB8C}\textbf{1.61} & \multicolumn{1}{c|}{\cellcolor[HTML]{FADB8C}\textbf{3.42}} & \cellcolor[HTML]{C8E0FC}\textbf{1.01} & \cellcolor[HTML]{C8E0FC}\textbf{0.32} & \cellcolor[HTML]{C8E0FC}\textbf{0.51} & \cellcolor[HTML]{FADB8C}\textbf{6.41} & \cellcolor[HTML]{FADB8C}\textbf{2.04} & \multicolumn{1}{c|}{\cellcolor[HTML]{FADB8C}\textbf{3.86}} & \cellcolor[HTML]{C8E0FC}\textbf{1.36} & \cellcolor[HTML]{C8E0FC}\textbf{0.43} & \cellcolor[HTML]{C8E0FC}\textbf{0.96} \\
    \bottomrule
    \end{tabular}
    }
    \caption{Cross-configuration generalization results on two held-out stacking topologies that are completely excluded from training. Together, these topologies contain 15 unseen configurations and 60 test cases. \raisebox{0pt}[0pt][0pt]{\colorbox[HTML]{FADB8C}{``All''}} reports average error over the full design, while\raisebox{0pt}[0pt][0pt]{\colorbox[HTML]{C8E0FC}{``Chip Domain''}} reports average error restricted to chiplet regions. The results validate that SPoTT transfers substantially better than all baselines to unseen 3D/3.5D configurations.}
    \label{tab:result}
    \vspace{-.15in}
\end{table*}

\subsection{Experimental Setup}
\label{sec:setup}
\subsubsection{Dataset Construction}

We construct a transient thermal dataset from commercial FEM simulations of 3D/3.5D IC designs under time-varying power excitation. To improve design diversity, the dataset spans variations in stacking topology, die geometry, and power profiles. Table~\ref{tab:dataset_variables} summarizes the design variables considered during dataset construction. We consider \textbf{28 chiplet stacking topologies}, characterized by stack-organization choices such as $N_{\text{stacks}}$ and $N_{\text{die}}$. Under each topology, we further vary chiplet geometry parameters and obtain 5-8 concrete configurations, resulting in \textbf{182 configurations} in total. We then randomly apply \textbf{26 generated power profiles} across these configurations and obtain \textbf{628 cases} in total. Each case corresponds to one configuration under one power workload and is exported as an irregular point cloud with static and dynamic attributes, as introduced in Section~\ref{sec:representation}. Convective heat transfer is applied at the top surface to model heat exchange with the cooling environment, while the remaining external boundaries are treated as adiabatic.

Each power profile has a total duration of 500\,s. To emphasize transient behavior before convergence, power variation is introduced within the first 100\,s and then extended as a constant profile over 100--500\,s. The power magnitude varies in the range of 0--1.2\,W, with 4--8 random fluctuations in the first 100\,s. The dataset is randomly split with an approximate train/validation/test ratio of 8:1:1, while reserving all cases from two held-out stacking topologies for testing. These two topologies cover \textbf{15 unseen configurations} and \textbf{60 cases}.


\subsubsection{Preprocessing}

Each case contains approximately $2.8\times10^4$ to $3.2\times10^4$ points. Features including point coordinates $\mathbf{x}_i$, static material properties $c_{p_i}$, $k_i$, and $\rho_i$, power $p_i^t$, and temperature $T_i^t$ are standardized using training-set statistics.
In the final model input, each point has 3 coordinate features and 3 material features, while $\mathbf{r}^{dom}_i$ and $\mathbf{r}^{mat}_i$ are 16-dimensional embeddings. 

\subsubsection{Model Setting}

The static encoder $\phi_s(\cdot)$ with two MLP layers maps the input features into latent node representations with hidden dimension 128. The neighborhood size is set to $k=8$.
The edge MLP $\phi_g(\cdot)$ contains three layers, while the source and leakage MLPs $\phi_{\mathrm{src}}(\cdot)$ and $\phi_{\mathrm{leak}}(\cdot)$ each contain two layers. The activation function is SiLU~\cite{ramachandran2017searching}.

\subsubsection{Training and Testing}

SPoTT is trained with AdamW~\cite{loshchilov2017decoupled}. The default optimizer settings are learning rate $1\times 10^{-3}$ and weight decay $1\times10^{-4}$, and gradient clipping with maximum norm $1.0$ is applied during training. The loss weights are set to $\lambda_{temporal}=0.2$ and $\lambda_{spatial}=1\times10^{-4}$. We train the model on rollout windows of length $H=24$, where each training iteration randomly samples a start step from one case. 
The full training schedule runs for 50 epochs and requires approximately 18.6 hours of wall-clock time on a NVIDIA RTX 4090 GPU.

To reduce exposure bias, we adopt scheduled teacher forcing~\cite{bengio2015scheduled} during training. The probability of using ground-truth temperature as the next-step input decreases linearly from $1.0$ to $0.3$ across training. During validation and testing, the model performs a fully autoregressive rollout from the initial temperature field over all 500 time steps (1\,s per step) without teacher forcing.

\subsubsection{Error Metrics}
We report three point-wise error metrics over all evaluated points and time steps. The first metric is the mean absolute error $\mathrm{MAE}=\frac{1}{NH}\sum_{t}\sum_{i}|\hat{T}_i^t-T_i^t|$. The second metric is the relative MAE percentage $\mathrm{MAE}\%$, where each absolute error is divided by $|T_i^t|$. The third metric is the mean error $\mathrm{ME}=\frac{1}{NH}\sum_{t}\sum_{i}(\hat{T}_i^t-T_i^t)$.
These three metrics jointly reflect absolute error magnitude, relative prediction error, and signed bias. In addition to these full-field metrics, we also report domain-wise mean-temperature errors on selected chiplet domains as an auxiliary evaluation.

\begin{figure}[!t]
\centering
\vspace{-.12in}
\begin{subfigure}{\linewidth}
   \centering
    \includegraphics[width=0.88\linewidth]{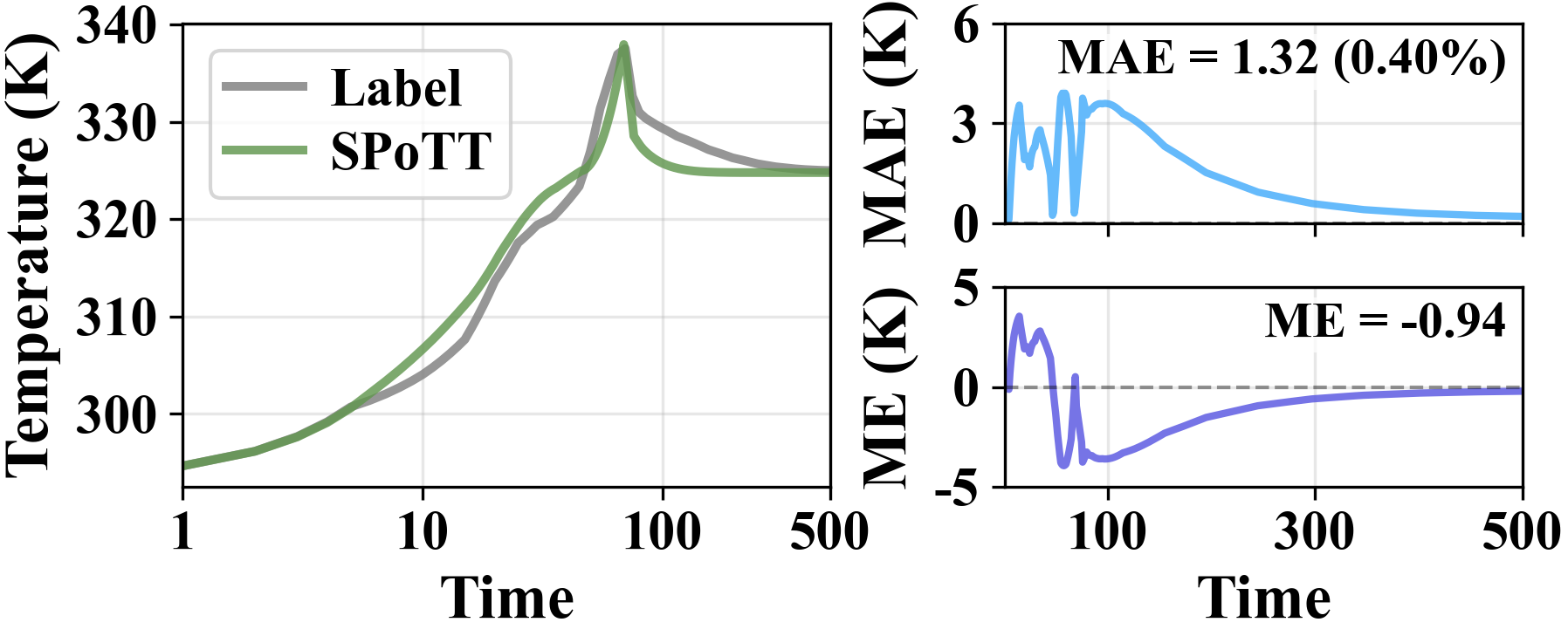}
    \vspace{-.1in}
    \caption{
    A chiplet region that is side-by-side with the vertical pair.
    }
    \label{fig:result_all_a}
\end{subfigure}

\begin{subfigure}{\linewidth}
   \centering
    \includegraphics[width=0.88\linewidth]{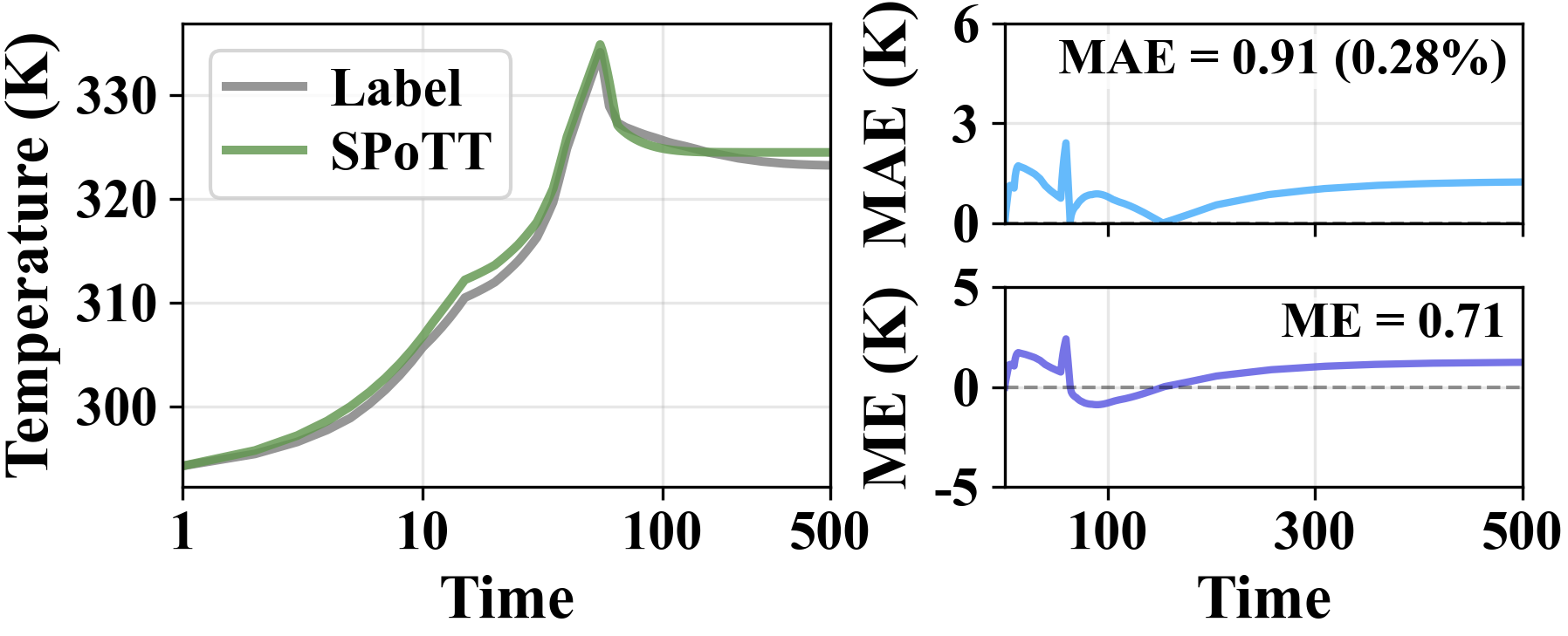}
    \vspace{-.1in}
    \caption{
    One chiplet region in the vertical pair.
    }
    \label{fig:result_all_b}
\end{subfigure}

\begin{subfigure}{\linewidth}
   \centering
    \includegraphics[width=0.88\linewidth]{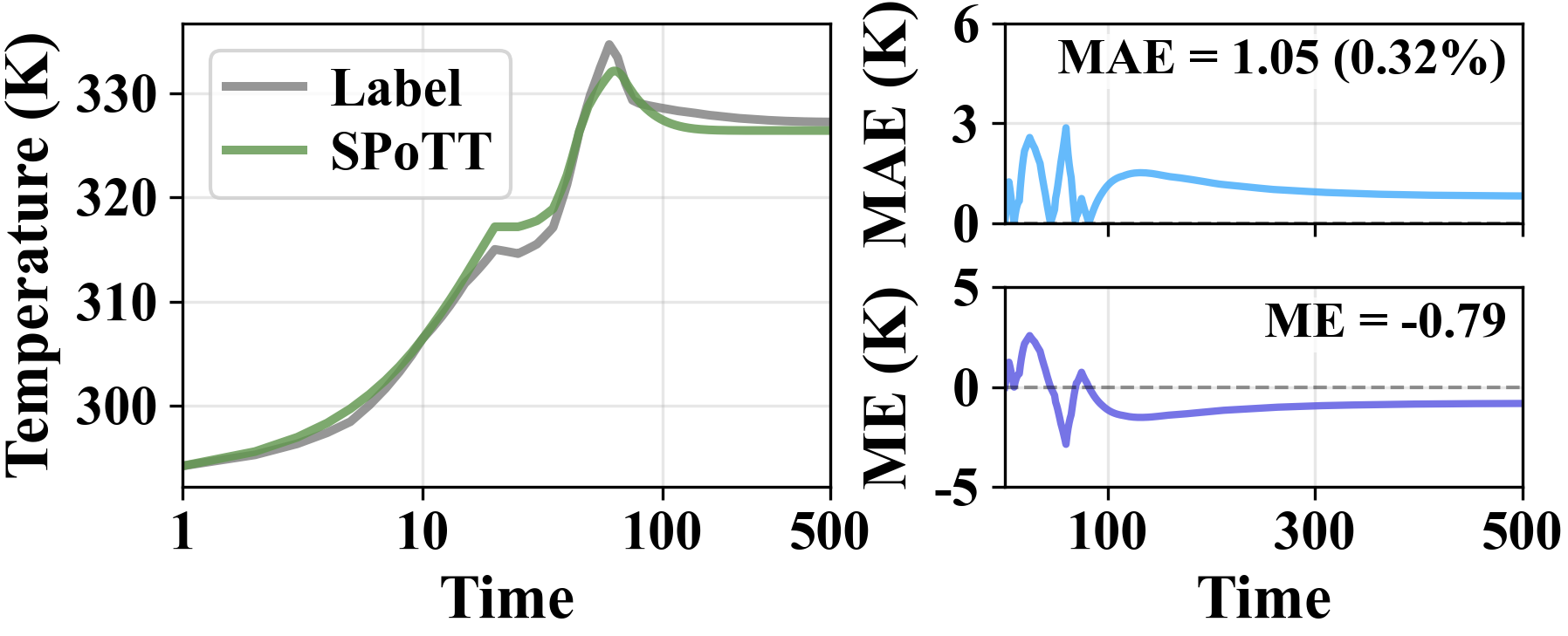}
    \vspace{-.1in}
    \caption{
    The other chiplet region in the same vertical pair.
    }
    \label{fig:result_all_c}
\end{subfigure}
\vspace{-.2in}
\caption{Detailed transient temperature traces and error curves for three chiplet regions from one test case in Topology~1. Each plot shows the FEM label, the SPoTT prediction, and the corresponding prediction error over 500\,s. Fig.~\ref{fig:result_all_b} and Fig.~\ref{fig:result_all_c} correspond to a vertically related chiplet pair, while Fig.~\ref{fig:result_all_a} is side-by-side with them.}
\label{fig:result_all}
\vspace{-.2in}
\end{figure}

\subsection{Baseline Comparison}
We use Yang~\cite{yang2025efficient} as a baseline for transient thermal prediction. Following the published method description, we construct a comparable point-based baseline using spatial coordinates, raw power features, thermal features, space-windowed power summaries, and time-decayed power features. We then train XGBoost regressors~\cite{chen2016xgboost} to predict temperature increments autoregressively and roll out the temperature trajectory step by step.

We also include two additional baselines that can operate directly on the native point-cloud data. PC-XGBoost is a point-cloud spatio-temporal predictor implemented with XGBoost~\cite{chen2016xgboost}. It uses node coordinates, material/domain attributes, current temperature and power, short power history, and $k$NN neighborhood statistics to predict the temperature increment. GraphSAGE is a graph neural predictor implemented with GraphSAGE~\cite{hamilton2017inductive}. It constructs a $k$NN graph over the points and uses stacked message-passing layers to predict the temperature increment from node and neighbor features. For fair comparison, all baselines and SPoTT are trained and evaluated on the same dataset, and transient temperature fields generated by commercial FEM tools are used as the ground truth.

\subsection{Generalization Across Configurations}

We evaluate cross-configuration generalization on the two held-out topologies. This split is more challenging than random case-level evaluation because the model must generalize to unseen structural layouts rather than interpolate within observed configurations.

\subsubsection{Overall Results}

As shown in Table~\ref{tab:result}, SPoTT consistently outperforms Yang~\cite{yang2025efficient}, PC-XGBoost~\cite{chen2016xgboost}, and GraphSAGE~\cite{hamilton2017inductive} on both held-out topologies and under both evaluation views. Compared with Yang~\cite{yang2025efficient}, SPoTT reduces full-design MAE from 47.38\,K to 5.07\,K on Topology~1 and from 38.64\,K to 6.41\,K on Topology~2, corresponding to 89.3\% and 83.4\% reductions, respectively. Compared with GraphSAGE, the strongest baseline, SPoTT reduces chip-domain MAE from 3.15\,K to 1.01\,K on Topology~1 and from 2.73\,K to 1.36\,K on Topology~2. Averaged over all 60 held-out cases, the chip-domain MAE of SPoTT is 1.16\,K. PC-XGBoost benefits from point-level and neighborhood statistics, but these hand-crafted features do not explicitly preserve heat-flow direction during autoregressive rollout. GraphSAGE further improves accuracy through learned message passing, but its generic aggregation does not directly encode the local temperature-difference structure of heat diffusion. These results show that the physics-guided temperature increment update improves cross-configuration transfer beyond generic point-cloud or graph message-passing predictors.

\subsubsection{Representative Chiplet Transient Temperature}

Fig.~\ref{fig:result_all} provides a more detailed chiplet-level view on one representative test case from held-out Topology~1. Across all three examples, the SPoTT prediction remains highly consistent with the label waveform, including the rapid rise in the early stage and the later convergence trend, while the error stays small throughout the trajectory. This shows that SPoTT also preserves chiplet-level transient behavior on unseen topologies.

\subsection{Runtime}
Unlike the FEM solver, SPoTT requires a one-time preprocessing of about 6\,min and training of 18.6\,h. Once trained, SPoTT evaluates a new design in only 7 to 8\,s, while the FEM solver requires about 50\,min per design, which corresponds to an around 400$\times$ speedup at inference time.
Table~\ref{tab:runtime} summarizes the runtime comparison against FEM. The reported speedup is relative to FEM only. Compact thermal models~\cite{huang2006hotspot,sridhar20103d} are outside the scope of this comparison.

\begin{table}[H]
\centering
\renewcommand{\arraystretch}{0.8}
\resizebox{0.46\textwidth}{!}{
\begin{tabular}{c||c|c|c}
\toprule
\textbf{Method} & \textbf{Preprocessing} & \textbf{Training} & \textbf{Per-design Runtime} \\
\midrule\midrule
FEM solver & -- & -- & $\sim$50\,min \\
\rowcolor[HTML]{C6EFCE}\textbf{SPoTT} & \textbf{$\sim$6\,min} & \textbf{18.6\,h} & \textbf{$\sim$7--8\,s} \\
\bottomrule
\end{tabular}
}
\caption{Runtime comparison between. Preprocessing and training are one-time costs of SPoTT.}
\label{tab:runtime}
\vspace{-.2in}
\end{table}

\begin{table}[t]
\centering
\renewcommand{\arraystretch}{0.9}
\resizebox{0.46\textwidth}{!}{
\begin{tabular}{c||c|c|c}
\toprule
\textbf{Strategy} & \textbf{\begin{tabular}[c]{@{}c@{}}SPoTT Pred.\\ Peak Temp. (K)\end{tabular}} & \textbf{\begin{tabular}[c]{@{}c@{}}FEM Peak\\ Temp. (K)\end{tabular}} & \textbf{\begin{tabular}[c]{@{}c@{}}Reduction vs.\\ Baseline (K)\end{tabular}} \\
\midrule\midrule
Baseline layout & 359.10 & 358.72 & -- \\
Random search & 355.40 & 355.86 & 2.86 \\
Power-aware heuristic & 354.21 & 354.62 & 4.10 \\
Stack-aware heuristic & 353.74 & 353.98 & 4.74 \\
\rowcolor[HTML]{C6EFCE}\textbf{SPoTT-guided} & \textbf{352.96} & \textbf{353.31} & \textbf{5.41} \\
\bottomrule
\end{tabular}
}
\caption{FEM-validated comparison of die layout strategies under the same transient power workload.}
\label{tab:case}
\end{table}

\subsection{Ablation Study}

\begin{figure}[t]
    \centering
    \includegraphics[width=0.485\textwidth]{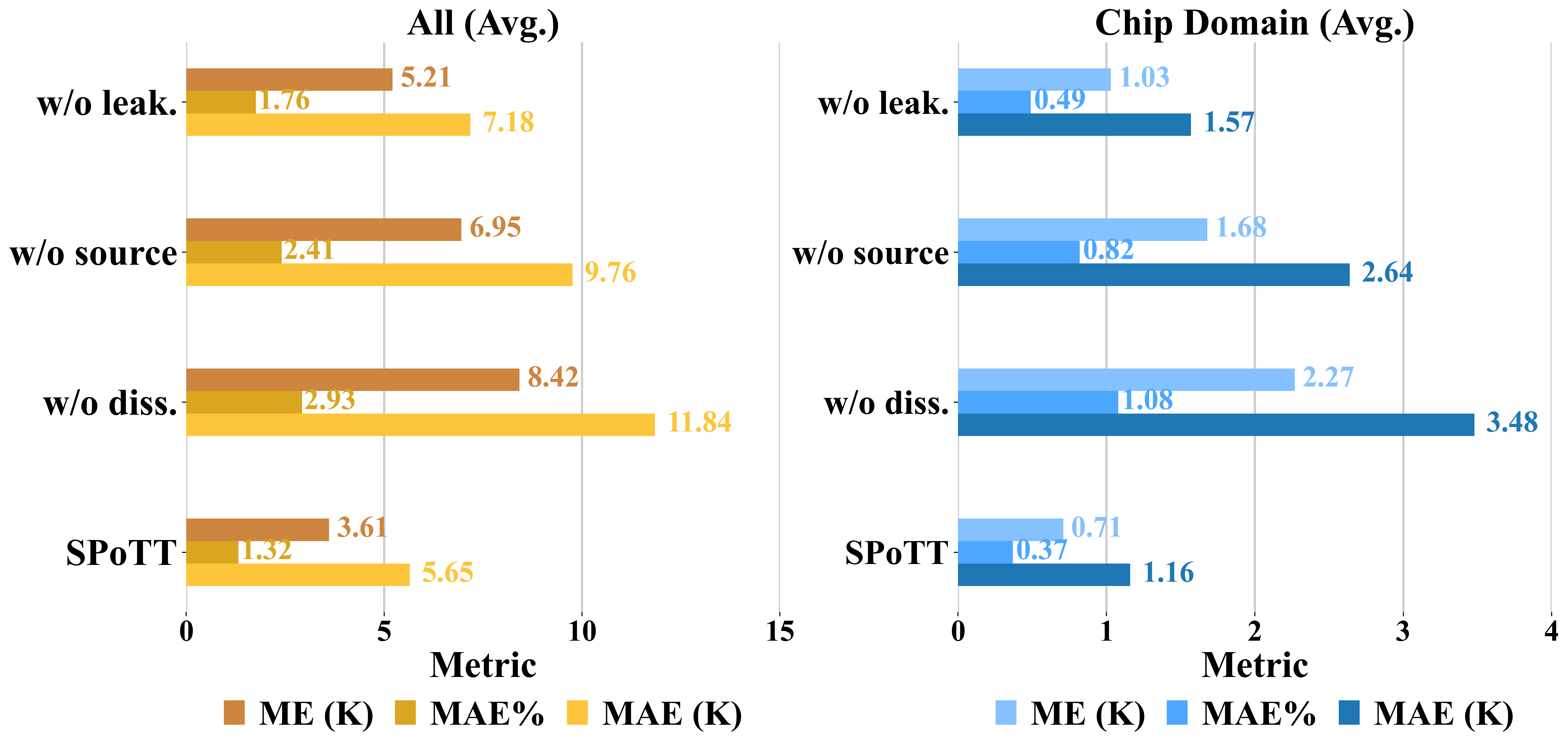}
    \vspace{-.25in}
    \caption{Ablation study of SPoTT.}
    \label{fig:ablation}
    \vspace{-.25in}
    \end{figure}

We ablate three key components of the physics-guided temperature increment update: the heat diffusion term, the power-driven source term $s_i^t$, and the environmental leakage term $\ell_i^t$. As shown in Fig.~\ref{fig:ablation}, removing the heat diffusion term raises the full-design MAE from 5.65\,K to 11.84\,K, the largest degradation, since local thermal propagation is the core of the update. Removing the power-driven source term also degrades the accuracy, which shows the importance of explicitly modeling the temperature rise under time-varying power. Removing the environmental leakage term causes a smaller but consistent drop, because this term mainly stabilizes long-horizon rollout and reduces prediction bias. We further study the sensitivity of SPoTT to the neighborhood size $k$. With the default $k=8$, SPoTT achieves a full-design MAE of 5.65\,K, and $k=16$ changes it only slightly to 5.72\,K. A larger $k=32$ raises the MAE to 7.91\,K, because an overly large neighborhood includes distant or cross-domain nodes and over-smooths the prediction during long autoregressive rollout.

\subsection{Design Case Study}
\label{sec:case}

We further consider a thermal-aware die layout exploration task, where many candidate configurations must be screened before expensive FEM validation. Given a fixed chiplet set, package outline, and transient power workload, the objective is to identify a die layout that minimizes the peak transient temperature while satisfying geometric layout constraints. A design space of 200 candidate floorplan configurations is first generated by varying chiplet regions, lateral die locations, and relative stacking arrangements. SPoTT evaluates all candidates and ranks them by predicted peak temperature. The top-ranked candidates are then used to guide local refinement, where 25 neighboring die layouts are generated around promising regions of the design space. SPoTT re-evaluates the refined candidates, and only the top-5 candidates are validated by the commercial FEM solver.

Table~\ref{tab:case} compares the SPoTT-guided layout with several die layout strategies: the initial reference floorplan (baseline layout), random search over the same design space, a power-aware heuristic that separates high-power chiplets laterally, and a stack-aware heuristic that further avoids placing high-power chiplets in strongly coupled stacked positions. All strategies are evaluated under the same transient power workload, and their selected designs are validated by FEM simulation. The SPoTT-guided layout achieves the lowest FEM peak temperature among the evaluated strategies, reducing the peak temperature by 5.41\,K compared with the baseline layout. On the five FEM-validated candidates, the peak-temperature MAE between SPoTT prediction and FEM validation is 0.39\,K. SPoTT evaluates all 225 candidates in approximately 31.8 minutes, whereas exhaustive FEM evaluation would require over 187 hours based on the average per-design FEM runtime.

%% file: _txt/5_conclusion.tex

\section{Conclusion}

In this work, we propose SPoTT, a physics-guided spatio-temporal point cloud framework for design-stage transient thermal analysis in 3D/3.5D ICs.
SPoTT is designed for fast iteration in the design loop and enables rapid screening of candidate configurations before FEM validation when engineers need rapid feedback on temperature evolution under time-varying power.
Beyond high accuracy and efficiency, SPoTT emphasizes transient behavior on irregular three-dimensional geometry and retains physically meaningful structure in the learned update, rather than collapsing the task to steady-state estimation or rigid grid abstractions.
A design-stage die layout case study further demonstrates the practical value of SPoTT for iterative 3D/3.5D IC exploration.

\section*{Content Generated by AI}
\vspace{-.05in}
ChatGPT assisted with prose editing and code generation, primarily in Section~\ref{sec:experiments}. The authors reviewed all AI-assisted content and take full responsibility for the final work.

%% file: references_1.bib
@article{ramachandran2017searching,
  title={Searching for activation functions},
  author={Ramachandran, Prajit and Zoph, Barret and Le, Quoc V},
  journal={arXiv preprint arXiv:1710.05941},
  year={2017}
}

@inproceedings{dugas2000incorporating,
  title={Incorporating Second-Order Functional Knowledge for Better Option Pricing},
  author={Dugas, Charles and Bengio, Yoshua and B{\'e}lisle, Fran{\c{c}}ois and Nadeau, Claude and Garcia, Ren{\'e}},
  booktitle={Advances in Neural Information Processing Systems 13},
  year={2000}
}


%% file: references_2.bib
@inproceedings{hamilton2017inductive,
  title={Inductive representation learning on large graphs},
  author={Hamilton, William L and Ying, Rex and Leskovec, Jure},
  booktitle={Advances in neural information processing systems},
  volume={30},
  year={2017}
}

@article{loshchilov2017decoupled,
  title={Decoupled weight decay regularization},
  author={Loshchilov, Ilya and Hutter, Frank},
  journal={arXiv preprint arXiv:1711.05101},
  year={2017}
}

@inproceedings{chen2016xgboost,
  title={Xgboost: A scalable tree boosting system},
  author={Chen, Tianqi and Guestrin, Carlos},
  booktitle={Proceedings of the 22nd acm sigkdd international conference on knowledge discovery and data mining},
  pages={785--794},
  year={2016}
}

@article{bengio2015scheduled,
  title={Scheduled sampling for sequence prediction with recurrent neural networks},
  author={Bengio, Samy and Vinyals, Oriol and Jaitly, Navdeep and Shazeer, Noam},
  journal={Advances in neural information processing systems},
  volume={28},
  year={2015}
}

@article{Bronstein_2017,
   title={Geometric Deep Learning: Going beyond Euclidean data},
   volume={34},
   ISSN={1558-0792},
   url={http://dx.doi.org/10.1109/MSP.2017.2693418},
   DOI={10.1109/msp.2017.2693418},
   number={4},
   journal={IEEE Signal Processing Magazine},
   publisher={Institute of Electrical and Electronics Engineers (IEEE)},
   author={Bronstein, Michael M. and Bruna, Joan and LeCun, Yann and Szlam, Arthur and Vandergheynst, Pierre},
   year={2017},
   month=jul, pages={18–42} }

@misc{qi2017pointnetdeephierarchicalfeature,
      title={PointNet++: Deep Hierarchical Feature Learning on Point Sets in a Metric Space}, 
      author={Charles R. Qi and Li Yi and Hao Su and Leonidas J. Guibas},
      year={2017},
      eprint={1706.02413},
      archivePrefix={arXiv},
      primaryClass={cs.CV},
      url={https://arxiv.org/abs/1706.02413}, 
}

@inproceedings{wang2024exploiting,
  title={Exploiting 2.5 d/3d heterogeneous integration for ai computing},
  author={Wang, Zhenyu and Sun, Jingbo and Goksoy, Alper and Mandal, Sumit K and Liu, Yaotian and Seo, Jae-Sun and Chakrabarti, Chaitali and Ogras, Umit Y and Chhabria, Vidya and Zhang, Jeff and others},
  booktitle={2024 29th Asia and South Pacific Design Automation Conference (ASP-DAC)},
  pages={758--764},
  year={2024},
  organization={IEEE}
}

@inproceedings{ku2025innovative,
  title={Innovative SoIC{\textregistered} Cool-Stacking Technology to Overcome the Thermal Wall of Future High Performance Compute},
  author={Ku, Terry and Tsai, CH and Tsui, RF and Twu, JC and Lu, SW and Hsieh, CC and Liu, CS and Yu, Douglas CH},
  booktitle={2025 IEEE 75th Electronic Components and Technology Conference (ECTC)},
  pages={292--296},
  year={2025},
  organization={IEEE}
}

@inproceedings{bailey2024package,
  title={Package Modeling and Analysis for Heterogeneous Integration},
  author={Bailey, Christopher and Hwang, Leslie and Praful, Fnu Pallavi},
  booktitle={Proceedings of the 43rd IEEE/ACM International Conference on Computer-Aided Design},
  pages={1--7},
  year={2024}
}

@inproceedings{huang2025self,
  title={Self-Attention to Operator Learning-based 3D-IC Thermal Simulation},
  author={Huang, Zhen and Wang, Hong and Yang, Wenkai and Tang, Muxi and Xie, Depeng and Lin, Ting-Jung and Zhang, Yu and Xing, Wei W and He, Lei},
  booktitle={2025 62nd ACM/IEEE Design Automation Conference (DAC)},
  pages={1--7},
  year={2025},
  organization={IEEE}
}

@inproceedings{zhou2025asrr,
  title={ASRR-PINN: Adaptive Sub-Regional Random Resampling-Based PINN for Thermal Analysis of 3D-ICs},
  author={Zhou, Zijian and Tang, Min and Chen, Liang},
  booktitle={2025 62nd ACM/IEEE Design Automation Conference (DAC)},
  pages={1--7},
  year={2025},
  organization={IEEE}
}

@article{wang2025hisim,
  title={HISIM: Analytical Performance Modeling and Design Space Exploration of 2.5 D/3D Integration for AI Computing},
  author={Wang, Zhenyu and Nalla, Pragnya Sudershan and Sun, Jingbo and Goksoy, A Alper and Mandal, Sumit K and Seo, Jae-sun and Chhabria, Vidya A and Zhang, Jeff and Chakrabarti, Chaitali and Ogras, Umit Y and others},
  journal={IEEE Transactions on Computer-Aided Design of Integrated Circuits and Systems},
  year={2025},
  publisher={IEEE}
}

@inproceedings{wang2024aro,
  title={ARO: Autoregressive operator learning for transferable and multi-fidelity 3D-IC thermal analysis with active learning},
  author={Wang, Mingyue and Cheng, Yuanqing and Zeng, Weiheng and Lu, Zhenjie and Pavlidis, Vasilis F and Xing, Wei},
  booktitle={Proceedings of the 43rd IEEE/ACM International Conference on Computer-Aided Design},
  pages={1--9},
  year={2024}
}

@inproceedings{chen2022fast,
  title={Fast thermal analysis for chiplet design based on graph convolution networks},
  author={Chen, Liang and Jin, Wentian and Tan, Sheldon X-D},
  booktitle={2022 27th Asia and South Pacific Design Automation Conference (ASP-DAC)},
  pages={485--492},
  year={2022},
  organization={IEEE}
}

@inproceedings{ma2021tap,
  title={TAP-2.5 D: A thermally-aware chiplet placement methodology for 2.5 D systems},
  author={Ma, Yenai and Delshadtehrani, Leila and Demirkiran, Cansu and Abellan, Jos{\'e} L and Joshi, Aiav},
  booktitle={2021 Design, Automation \& Test in Europe Conference \& Exhibition (DATE)},
  pages={1246--1251},
  year={2021},
  organization={IEEE}
}

@article{yu2025deepoheat,
  title={DeepOHeat-v1: Efficient Operator Learning for Fast and Trustworthy Thermal Simulation and Optimization in 3D-IC Design},
  author={Yu, Xinling and Liu, Ziyue and Li, Hai and Li, Yixing and Ai, Xin and Zeng, Zhiyu and Young, Ian and Zhang, Zheng},
  journal={arXiv preprint arXiv:2504.03955},
  year={2025}
}

@inproceedings{liu2023deepoheat,
  title={DeepOHeat: operator learning-based ultra-fast thermal simulation in 3D-IC design},
  author={Liu, Ziyue and Li, Yixing and Hu, Jing and Yu, Xinling and Shiau, Shinyu and Ai, Xin and Zeng, Zhiyu and Zhang, Zheng},
  booktitle={2023 60th ACM/IEEE Design Automation Conference (DAC)},
  pages={1--6},
  year={2023},
  organization={IEEE}
}

@inproceedings{woon2023thermal,
  title={Thermal dissipation in stacked devices},
  author={Woon, WY and Vaziri, Sam and Shih, CC and Datye, I and Malakoutian, M and Hsu, James and Yang, KF and Huang, JR and Shen, TM and Chowdhury, S and others},
  booktitle={2023 International Electron Devices Meeting (IEDM)},
  pages={1--4},
  year={2023},
  organization={IEEE}
}

@inproceedings{yang2025efficient,
  title={Efficient ML-Based Transient Thermal Prediction for 3D-ICs},
  author={Yang, Yun-Feng and Wang, Wei-Shen and Lee, Yung-Jen and Li, James Chien-Mo and Chang, Norman and Kumar, Akhilesh and Li, Ying-Shiun and Yen, Jessica and Lin, Lang},
  booktitle={Proceedings of the 30th Asia and South Pacific Design Automation Conference},
  pages={628--634},
  year={2025}
}

@inproceedings{juan2012learning,
  title={A learning-based autoregressive model for fast transient thermal analysis of chip-multiprocessors},
  author={Juan, Da-Cheng and Zhou, Huapeng and Marculescu, Diana and Li, Xin},
  booktitle={17th Asia and South Pacific Design Automation Conference},
  pages={597--602},
  year={2012},
  organization={IEEE}
}

@inproceedings{kumar2022ml,
  title={Ml-based fast on-chip transient thermal simulation for heterogeneous 2.5 d/3d ic designs},
  author={Kumar, Akhilesh and Chang, Norman and Geb, David and He, Haiyang and Pan, Stephen and Wen, Jimin and Asgari, Saeed and Abarham, Mehdi and Ortiz, Chris},
  booktitle={2022 International Symposium on VLSI Design, Automation and Test (VLSI-DAT)},
  pages={1--8},
  year={2022},
  organization={IEEE}
}

@inproceedings{zhu2024fasttherm,
  title={Fasttherm: Fast and stable full-chip transient thermal predictor considering nonlinear effects},
  author={Zhu, Tianxiang and Wang, Qipan and Lin, Yibo and Wang, Runsheng and Huang, Ru},
  booktitle={Proceedings of the 43rd IEEE/ACM International Conference on Computer-Aided Design},
  pages={1--9},
  year={2024}
}

@article{huang2006hotspot,
  title={HotSpot: A compact thermal modeling methodology for early-stage VLSI design},
  author={Huang, Wei and Ghosh, Shougata and Velusamy, Sivakumar and Sankaranarayanan, Karthik and Skadron, Kevin and Stan, Mircea R},
  journal={IEEE Transactions on Very Large Scale Integration (VLSI) Systems},
  volume={14}, number={5}, pages={501--513}, year={2006}
}

@inproceedings{sridhar20103d,
  title={3D-ICE: Fast compact transient thermal modeling for 3D ICs with inter-tier liquid cooling},
  author={Sridhar, Arvind and Vincenzi, Alessandro and Ruggiero, Martino and Brunschwiler, Thomas and Atienza, David},
  booktitle={2010 IEEE/ACM International Conference on Computer-Aided Design (ICCAD)},
  pages={463--470}, year={2010}
}
